# Self-similar change of invariance of change sequence as spontaneous pattern of evolution for motion: a holistic mechanics and analytics framework

**Xiaoming Yuan[a, b]✉, Sicheng Wang[a, b], Wei He[a, b]**

[a] State Key Laboratory of Advanced Electromagnetic Engineering and Technology, Huazhong University of Science and Technology, Wuhan 430074, China

[b] School of Electrical and Electronic Engineering, Huazhong University of Science and Technology, Wuhan 430074, China

✉Corresponding author: Xiaoming Yuan (yuanxm@hust.edu.cn)

Potential and kinetic energy concept has been historically the universal representation for fundamental problems across diversified disciplines especially physics etc., approaches including from the manifold and group of symmetry perspective developed so far for the problems have always been centering around Newton’s mechanics and calculus of analytics, the applicability of which to the more prevalent nonlinear non-conservative problems has been congenitally limited with the non-causal forced rather than causal inertial motion cognition for nonlinear motion and then the non-causal functional series methodology to the problems, as a result of which even though the problems can be formulated they can’t be mechanistically comprehended. It is recognized that the first principle constraint to the motion is however the conservation of the two-dimensional commutative and non-commutative of the potential and kinetic energy in the system, and therefore it will be the two-dimensional translational and rotational state of a rotating vector that will represent the potential or kinetic state of motion in the system, which will evolve inherently to follow an inertial change of invariance of change sequence of pattern as a result for the state of motion to be complying with the conservation constraint of the system, suggesting that functional series including Fourier transformation is bound to violate the conservation constraint of the system, and further a nonlinear non-conservative forced motion problem from the one-dimensional observed variable perspective is by nature an self-similar sequence of linear conservative problem from the two-dimensional hidden variable perspective. The hidden variable force-matter-motion-energy hierarchy of concepts is expected to form the foundation for a holistic mechanics and analytics framework, allowing not only for formulation but also comprehension to the problems, and is also expected to represent the root-cause mechanism for the least-action principle as well as the co-homology invariance widely applied across physics and mathematics.

Mechanical metaphor in the force-matter-motion framework has been taken historically for describing and interpreting phenomenon across diversified disciplines of natural and engineering, especially since the founding of Newton’s mechanics and calculus of analytics which offers quantifiable causality as conventionally recognized with the dual physical and mathematical connotations in the framework [1]. Classic mechanics and calculus however was established on the premise that only uniform linear motion is inertial motion with a balancing-and-unchanging and unbalancing-and-changing mechanism of evolution which is indispensable for causal reasoning of the motion[2], and in the meanwhile diversified nonlinear non-conservative form of motion as a whole was deemed as non-causal forced motion indicating that the motion will otherwise not take place unless an external force is applied while for the inertial motion the state of motion will remain unchanging as long as the applied force is balanced, leaving essentially the nonlinear non-conservative forced motion mechanistically incomprehensible [3][4]. Then the division and combination based reductionistic functional series means including Fourier transformation was deployed to approximate isolatedly the evolution of the force of application or state of the nonlinear motion, including also analytics based on manifolds and symmetric groups [5][6], congenitally the result of the approximation will not conform to the causal constraint between force and motion. It turns out that the classic mechanics and calculus applies only for the linear conservative scenario and for the nonlinear non-conservative problems even though relationships and equations can be formulated they can’t be mechanistically comprehended. Further development under the classic mechanics and analytics framework then has to be relying on the numerical or artificial intelligence basis of tools, which are indispensably limited by itself in causal reasoning under a cognitive architecture [7][8].

It is found as presented that for a potential and kinetic energy represented generalized system, the observed one-dimensional evolution of motion is essentially determined from the hidden two-dimensional constraint of conservation of energy, while the Newtonian mechanics and analytics has been established around observed variables, hidden variable based hierarchy of force-matter-motion-energy concepts will have to be developed.

The paper will first point out that it is the balancing or unbalancing of the hidden variable power that will be driving the unchanging or changing of the hidden variable state of motion in an observed variable potential and kinetic energy represented system, models for generalized passive kinetic and active potential devices are then established in the hidden variable framework for the nonlinear non-conservative scenario, the dynamics of interactions among the potential and kinetic devices are then discussed under the constraint of hidden variable conservation of energy in the system, the dual inertial invariance sequence of pattern for the evolution of matter and motion is then detailed in a causal and quantifiable manner, the last section of the paper will outline the holistic mechanics and analytics framework including an outlook on the applications.

## Hidden variable force-matter-motion-energy hierarchy of concepts dominating the potential and kinetic energy mechanics

Potential and kinetic energy at the core of classical mechanics including developments to the nonlinear and multi-body dynamics with either discrete or continuous medium has been universally the fundamental language of scientific methodology across diversified disciplines in nature and engineering from macro to micro of different levels. While for the real world scenario, it will be nonlinear non-conservative in term of attribute of the problems, the challenge to the problems when generalized lies essentially in the complexity of the potential or kinetic energy dependence to the force of application, as compared to the linear and conservative base scenario where physical and mathematical understandings to the problems can be readily developed via the existing hierarchy of concepts in classic mechanics and calculus [9][10]. From classic mechanics to nonlinear dynamics in a generalized single or coupled oscillator system of the nonlinear non-conservative scenario, in one way or the other the derivative development of the potential displacement or kinetic velocity will be nonlinearly related to each other in an active controllable or passive un-controllable manner forming therefore the nonlinear differential equations for the system, as is the case of the self-sustained Van der Pol oscillator with real coefficient or Stuart-Landau oscillator with complex coefficient for example [11][12][13]. On the other hand, a system that can be mathematically described via calculus of differentiation and integration will also represent at the same time a potential and kinetic system of physics. A generalized potential of spring and kinetic of mass, or equivalently potential of voltage and kinetic of current represented system is shown in Fig. 1, as a benchmark platform for the discussions in the rest of the paper.

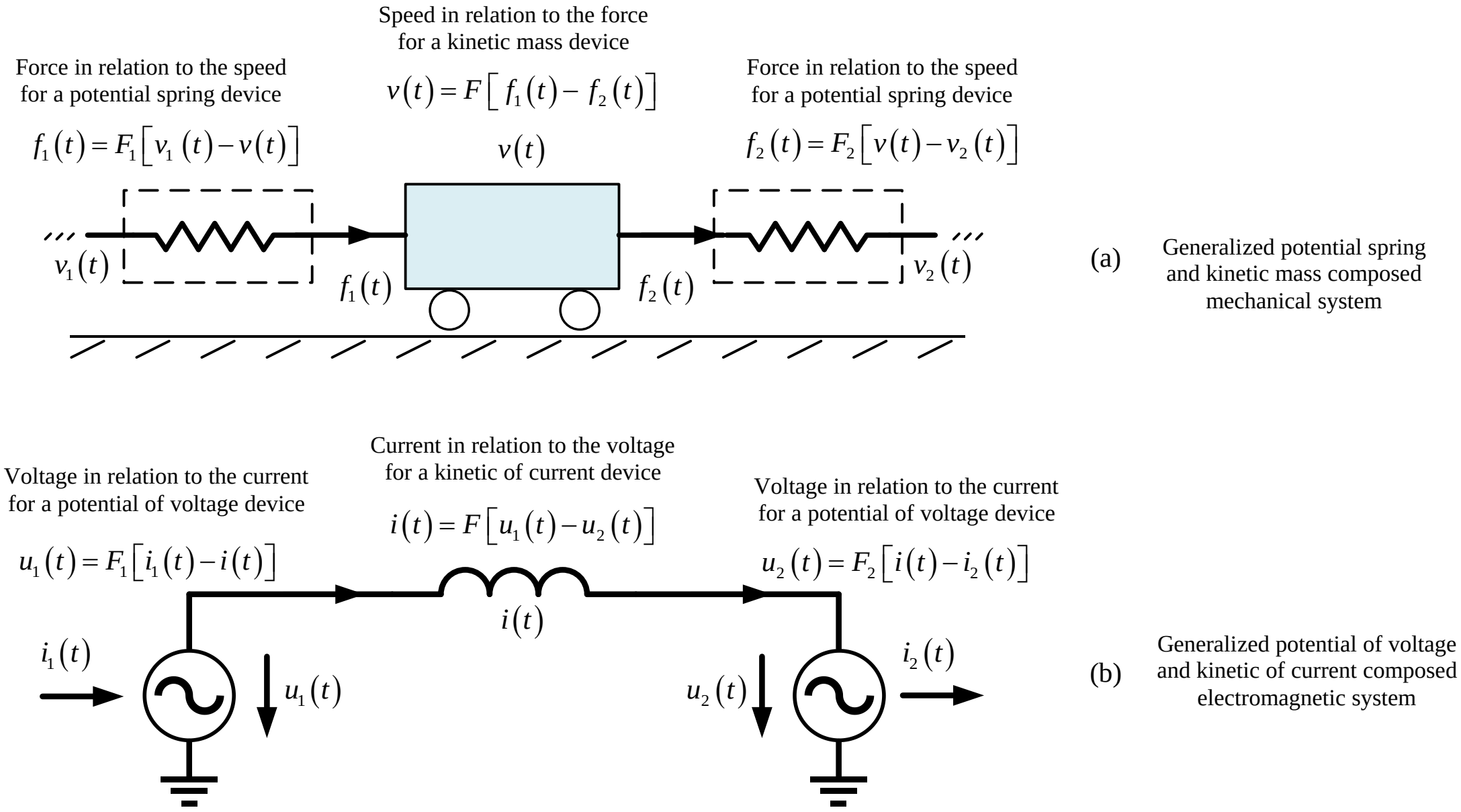

**Fig. 1 An active potential and passive kinetic device composed nonlinear non-conservative energy conservation system, representative of a baseline platform for exploration of fundamental challenges and solutions in a generalized system of diversified mechanical or electromagnetic nature of physics, operating in closed or open mode without or with energy supplying and consuming to the system.**

The potential or the kinetic energy will be composed of on the one hand a commutative differential mode of element for energy exchanging circulating between the potential and kinetic devices which allows for closed operation of the system without energy supplying and consuming, and on the other hand a non-commutative common mode of element for energy transferring passing through the potential and kinetic devices which will occur upon open system operation with energy supplying and consuming. With the independent and complete set of commutative and non-commutative energy flow decomposition, it is now the conservation of the two-dimensional commutative and non-commutative of the potential and kinetic energy separately, instead of the conservation of the one-dimensional potential and kinetic energy as a whole as has been historically recognized that will govern the operation of the system.

As a result of which the one-dimensional state of motion or force of application for either the potential or kinetic device will be determined necessarily by the independent and complete set of a two-dimensional translational and rotational state of the rotating vector representation for the alternatively changing state of motion or force of application, which will produce commutative and non-commutative power flow in the system ensuring conformance to the two-dimensional conservation of energy. The translational amplitude and rotational frequency of the state of motion for each of the potential or kinetic device in the system will remain unchanging, when the commutative and non-commutative power supplied to and consumed by the device generated from the quadrature and in-phase of the input and output of the force of application with the state of motion is balanced, and therefore no accumulation of commutative or non-commutative of power will take place with the device. And the state of motion for each of the potential or kinetic device will otherwise be changing when the supplied and consumed of power is unbalanced and accumulation of power will take place with the device, with the unbalancing and changing will evolve subjected to the conservation constraint of the commutative and non-commutative of power to the system.

The correspondence between the alternative variables and the rotating vector representations for the actual output of a potential of voltage device during balanced and unbalanced operation is shown in Fig. 2. While the observed variable variant of the alternative current or voltage will be represented by the hidden variable invariant of translational amplitude and rotational frequency of the rotating vector, the observed variable variant of the alternative non-commutative or commutative power will be represented by the hidden variable invariant of the in-phase or the quadrature projection of current multiplied by the amplitude of voltage. It is worth mentioning that unlike the alternative current or voltage which is two-dimensional by hidden variable, the alternative non-commutative or commutative power is however one-dimensional by hidden variable, given the in-phase or quadrature association of the alternative current to the voltage and the projection itself will now represent the alternation.

Then in spite of the complexity of the dependence of the state of motion to the force of application, it will be the balancing or unbalancing between the input and output of the commutative and non-commutative of power that will be driving the unchanging or changing of the translational amplitude and rotational frequency of the state of motion, via accumulation of the commutative and non-commutative power with the device. It is therefore the hidden variable commutative and non-commutative power and the hidden variable translational amplitude and rotational frequency state of motion that shall be deployed as variables for understanding the system operation.

Given the hidden variable based new hierarchy of mechanical concepts, physical and mathematical understandings to the nonlinear non-conservative problems can now also be developed correspondingly just like the existing hierarchy of observed variable concepts for the linear conservative situation.

Notifying in particular that the translational and rotational transformation between the observed and hidden variable state of motion for either the potential displacement or the kinetic velocity is essentially inherent to a potential and kinetic energy represented system characteristic of commutative and non-commutative energy conservation, reflecting the fundamental physics of symmetrical transformation with an energy conservative system.

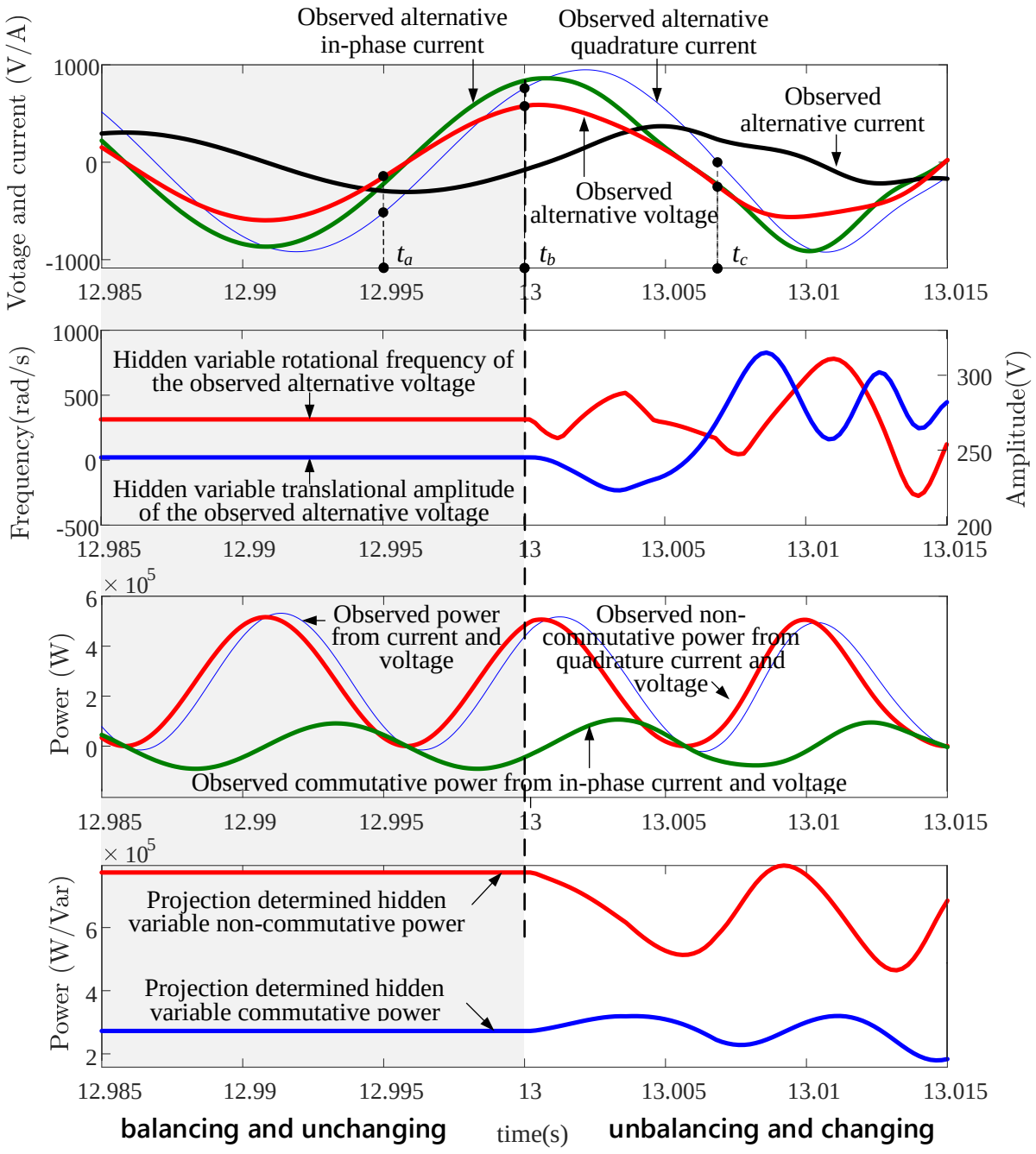

(a) Non-commutative and commutative power for output of the potential device in relation to the alternative in-phase and quadrature current decomposition over the alternative voltage

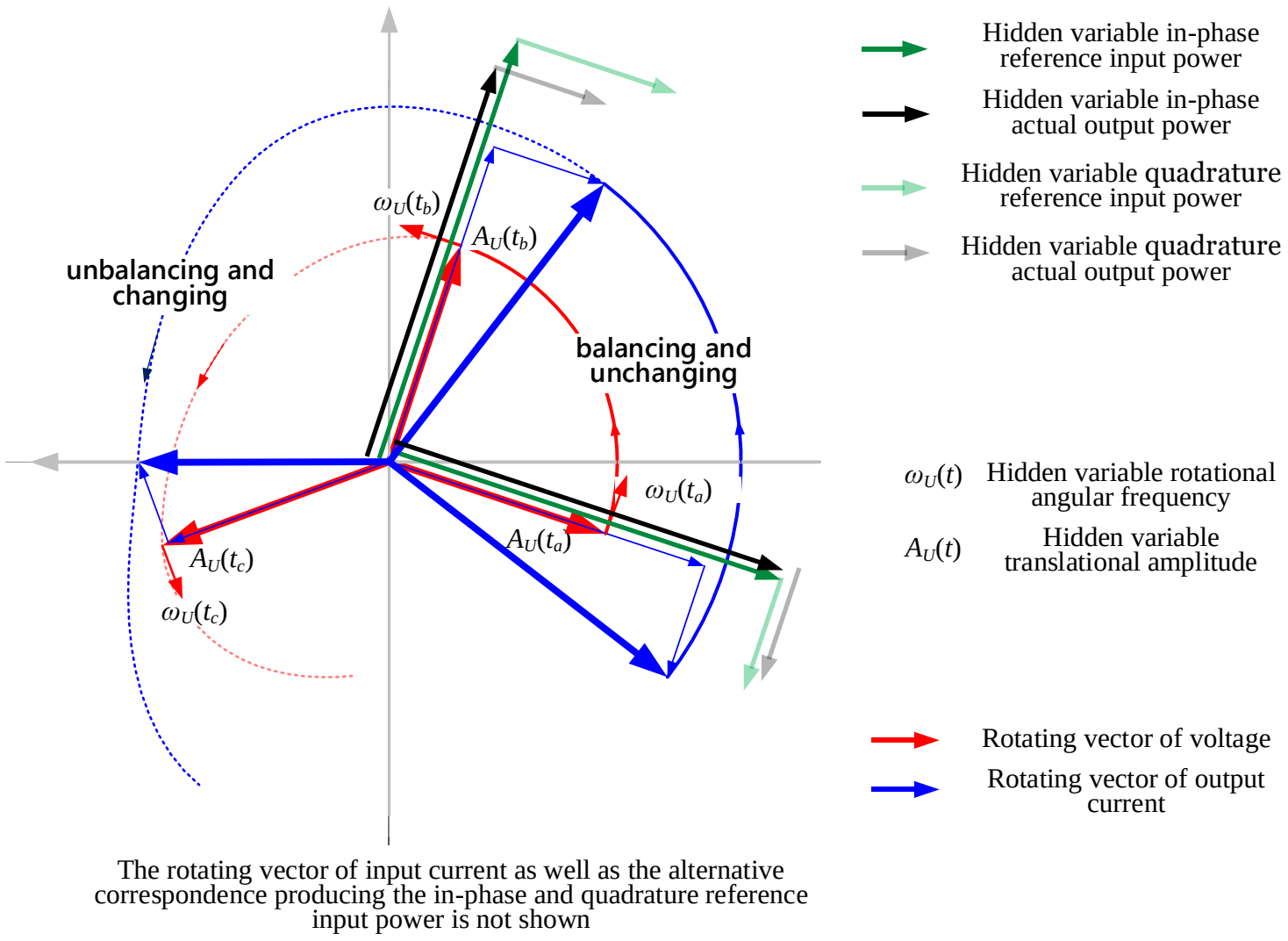

(b) Rotating vector representation of the alternative voltage and current in relation to the hidden variable non-commutative in-phase and commutative quadrature power

**Fig. 2 The alternative voltage and current generated corresponding to the two-dimensional translational and rotational state of motion necessarily as a result of conservation of the two-dimensional commutative and non-commutative energy in a potential and kinetic energy represented system, which produces the two-dimensional power conforming to the two-dimensional energy suggesting the consistency of the two-dimensional state of motion to the two-dimensional conservation of energy in the system, the details of the illustration showing the observed and hidden variable commutative and non-commutative power in relation to the quadrature and in-phase decomposition of the alternative kinetic current projected to the alternative potential voltage, as well as the unchanging-changing of the translational and rotational potential state of motion of voltage responding to the balancing-unbalancing of the commutative and non-commutative power between the actual output and the reference input power across the potential device in the system.**

## Essential minimal structure representation for active or passive potential and kinetic device of inertial motion

With mechanical system evolution can be generally represented by potential and kinetic device interaction, and with yet the hidden variable unbalancing-and-changing inertial representation for the observed variable nonlinear non-conservative forced motion relation, given the widely diversified specific configurations of the devices and systems however, the way to build up the inertial representation shall start always from identifying the rotating vector state of motion and force of application of the device either in the Cartesian or Polar coordinate, and then in particular deriving the relationship from the unbalancing between the reference and the actual of the quadrature and in-phase of the force of application to the amplitude and angular frequency of the state of motion. The physics of the unbalancing-and-changing representation in the cases of passive kinetic device and active potential device will be illustrated as the following.

A passive kinetic or potential device could be mass or spring in classic mechanics, or magnetic or electric field in electromagnetics, or motion or deformation of media in continuum mechanics, as well as inductor or capacitor in electrical engineering [14][15]. Taking inductor for example, though extensive research was conducted for example in physics for understanding the force and motion relation and in mathematics for resolving oscillatory integration [16], the inertia nature of the motion however was never consciously realized. During balanced operation the rotating voltage vector over the inductor produces quadrature rotating current vector with the amplitude of the current being in static relationship with frequency and amplitude of voltage, and the consuming commutative power being balanced by the supplying commutative power. As angular frequency and amplitude of the alternative voltage varying, the resultant alternative current through the inductor in relation to the alternative voltage as can be deducted from integration by parts mathematically, as described in the Method section for a kinetic device in active motion system, will be consisting of in addition to the quadrature “static” alternative component representing supplying of commutative power being balanced by the consuming of the inductor, also in-phase and quadrature “dynamic” alternative component representing supplying of non-commutative and commutative power being balanced by the accumulation of the inductor, corresponding in addition to a quadrature “static” projection of the voltage to the current yet also an in-phase and quadrature “dynamic” projection of the voltage to the current, as shown in Fig. 3. The hidden variable “dynamic” component of power so developed will drive the state of motion until balanced operation is reached and the inductor shall retain uniformed state of motion in the tangential frequency and radial amplitude direction, therefore motion of alternative current of the inductor under the force of alternative voltage is essentially inertial rather than forced motion. This remark holds true for an inductor operating in either active or passive motion system, with independent or interdependent relation for the motion in the tangential and angular direction, as described in the Method section.

$\omega_i$: frequency of passive kinetic current
$\omega_u$: frequency of applied voltage
$A_i$: amplitude of passive kinetic current
$A_u$: amplitude of applied voltage
$U_d^*$: in-phase projection voltage reference
$U_q^*$: quadrature projection voltage reference
$U_d$: actual in-phase projection voltage
$U_q$: actual quadrature projection voltage
$U_{derr}$: in-phase projection voltage error
$U_{qerr}$: quadrature projection voltage error

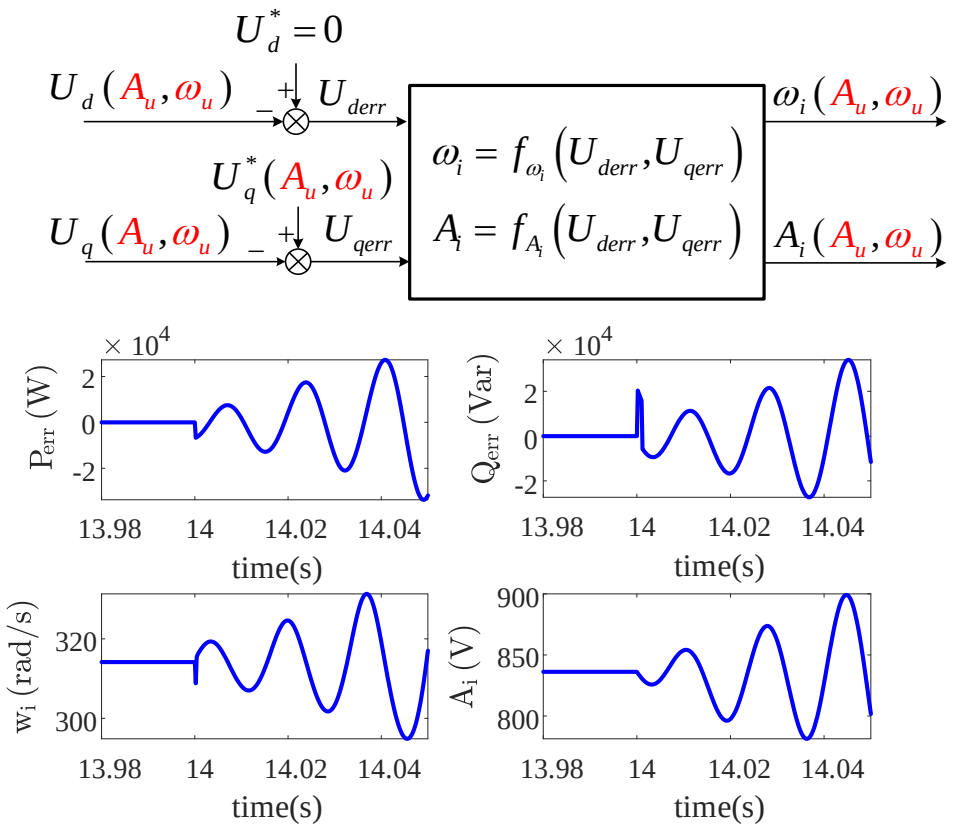

Principle of operation of generalized passive kinetic device -inductor
(See Method Section for details, with the in-phase and quadrature projection of voltage over current representing the non-commutative and commutative power for simplicity.)

Non-commutative and commutative power balancing

Rotational frequency and translational amplitude of current driven from non-commutative and commutative power balancing

**Fig. 3 Unchanging or changing of the rotational and translational state dependent on accumulation of balancing or unbalancing of the non-commutative and commutative power, demonstrating the inherent mechanism of inertia operation for the passive kinetic device of inductor and representing a unified methodology for modeling the passive device in an energy conservation system.**

It should be pointed out that the historical understanding of the perpendicular relation between voltage and current holds only right for the scenario of constant frequency and amplitude of the voltage. When the frequency or amplitude of the voltage changes, while the inductor will continue consuming commutative power as is the case with the constant frequency and amplitude scenario, it will also store non-commutative and commutative power driving the change of the angular frequency and amplitude of the current, dependent respectively on the primitives and derivatives of the angular frequency and amplitude variables of the voltage. In this case the perpendicular relation between voltage and current will no longer hold right, until the voltage derivatives related free components of power return to zero and meantime the voltage primitives related forced component remains constant. By the way, while for the straight line motion the state of motion will retain unless external force is applied, for the alternative state of motion however commutative power will have to be supplied to balance the concurrent commutative power consuming to retain the state of motion in angular frequency and amplitude.

$\omega_{ref}$: frequency reference
$\omega_U$: frequency of potential voltage
$A_U$: amplitude of potential voltage
$P_{ref}$: non-commutative power reference
$Q_{ref}$: commutative power reference
$P$: actual non-commutative power
$Q$: actual commutative power
$P_{err}$: non-commutative power error
$Q_{err}$: commutative power error

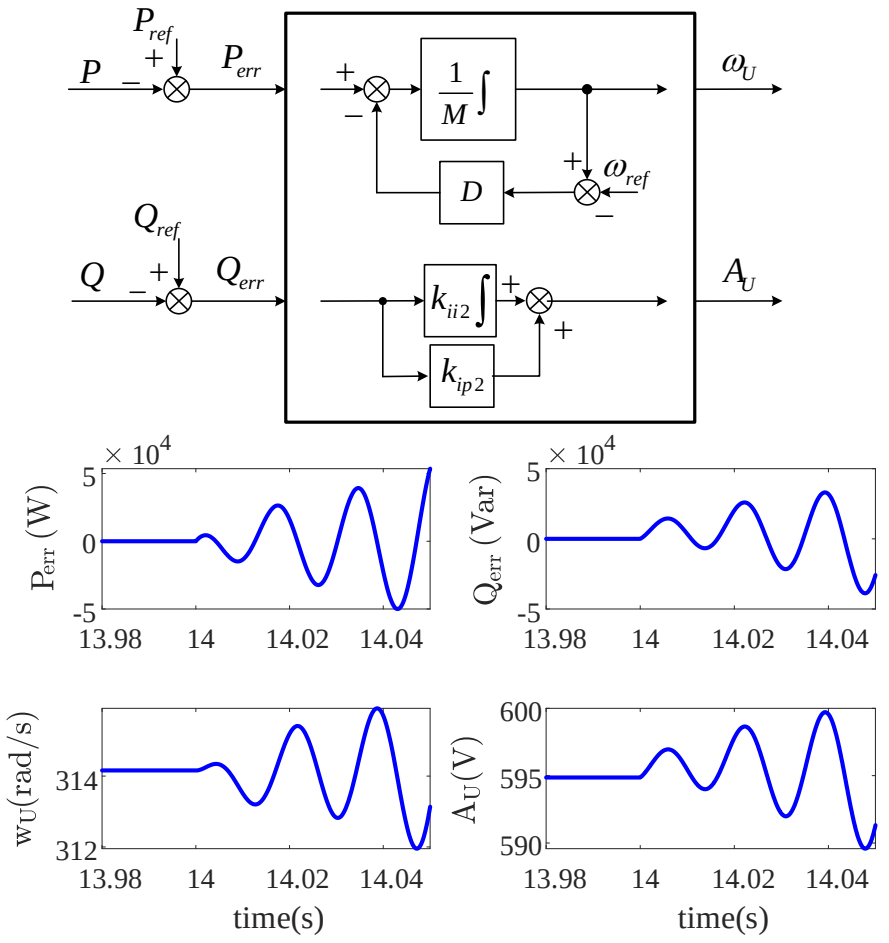

Operation principle of generalized active potential device – virtual synchronous generator or Stuart-Landau or Kuramoto oscillator

Non-commutative and commutative power balancing

Rotational frequency and translational amplitude of voltage driven from non-commutative and commutative power balancing

**Fig. 4 Unchanging or changing of the rotational and translational state dependent on accumulation of balancing or unbalancing of the non-commutative and commutative power, demonstrating the inherent mechanism of inertia operation of a generalized active potential device, for example synchronous generator in electric grid or Stuart-Landau oscillator in physics, and representing a unified methodology for modeling an active device in an energy conservation system.**

An active potential or kinetic device enables self-sustained oscillator in nonlinear dynamics, which composes in the meanwhile also a passive kinetic or potential device in the oscillator and represents a major development from classic mechanics, and shall function for example as a source or load term in electric grid, or a source or load term in the continuum media mechanics including electromagnetics, as well as synthetic gene oscillator in biology or active matter crossing physics and biology etc. [17][18][19]. During balanced operation of a mechanical system, as shown in Fig. 1, the rotating current vector of the kinetic current device as force of application to the active potential device will produce quadrature and in-phase projection over the rotating voltage vector, the commutative and non-commutative power output will be equally supplied from the input of commutative and commutative power to the active potential device, and therefore the translational amplitude and rotational angular frequency will remain unchanging. Then upon unbalancing of commutative and non-commutative power between input and output occurs, the amplitude and angular frequency of the rotating voltage vector will change with accumulation of the commutative and non-commutative power, with decoupled or coupled regulating relationship between the unbalancing of commutative and non-commutative power to the amplitude and angular frequency of the rotating vector depending on the designing of the device, until balanced operation is reached again and the device shall keep uniformed state of motion in translational amplitude and rotational angular frequency.

The unbalancing-and-changing physics of inertia is essential to generalized active potential or kinetic devices. Among the wide-spreading configurations of self-sustained oscillators in natural and engineering, the structure of the synchronous or virtual synchronous generator as source or load terms in the electric grid coincides as it is with the inertial configuration [20], as shown in Fig. 4, though the first principle balancing-unbalancing driving unchanging-changing mechanism has never been consciously realized for devices with the electric grid. With the long time period of success of the artificial electric grid, the inertial active potential device as minimal sustainable structure gets therefore unintentionally validated. Noting that empirically instead of rationally the amplitude and frequency as well as the quadrature and in-phase power especially in their static connotation has been historically deployed by electric grid, the physical implication of the amplitude and frequency as accumulation of quadrature and in-phase energy and therefore the time varying dynamic attribute of the amplitude and frequency has never been rationally realized.

On the other hand, for the known coupled Van der Pol oscillator or coupled Stuart-Landau oscillator which have been broadly applied across natural and engineering research [13], from the equations expressed in Polar coordinate variables it can be seen mathematically that it is the commutative and non-commutative power that determines the translational amplitude and rotational phase of the rotating vector, just like the coupled Kuramoto oscillator as the reduced form of the Stuart-Landau oscillator where the commutative power determined amplitude dynamics is unfortunately neglected [21], though again the balancing-unbalancing driving unchanging-changing mechanism of physics underlying the differential equations has never been rationally realized. The sin and cosine items in the coupled Stuart-Landau oscillator model represent essentially the in-phase non-commutative and quadrature commutative power respectively.

Notifying that the widely different structures of devices can be further classified when needed, depending on the next level of details of the active or passive devices, for example coupled amplitude and angular frequency control like the Genetic oscillator for classification based on controllability of the active devices [17].

## Commutative and non-commutative power balancing driving potential and kinetic device interaction

Considering again a system with active potential voltage devices as source and load, and passive kinetic current device connecting source to the load, as shown in Fig. 1, then without regard to the initial points of operation of the hidden variables with the devices, the interaction dynamics among the potential and kinetic devices in the system will be discussed as follows.

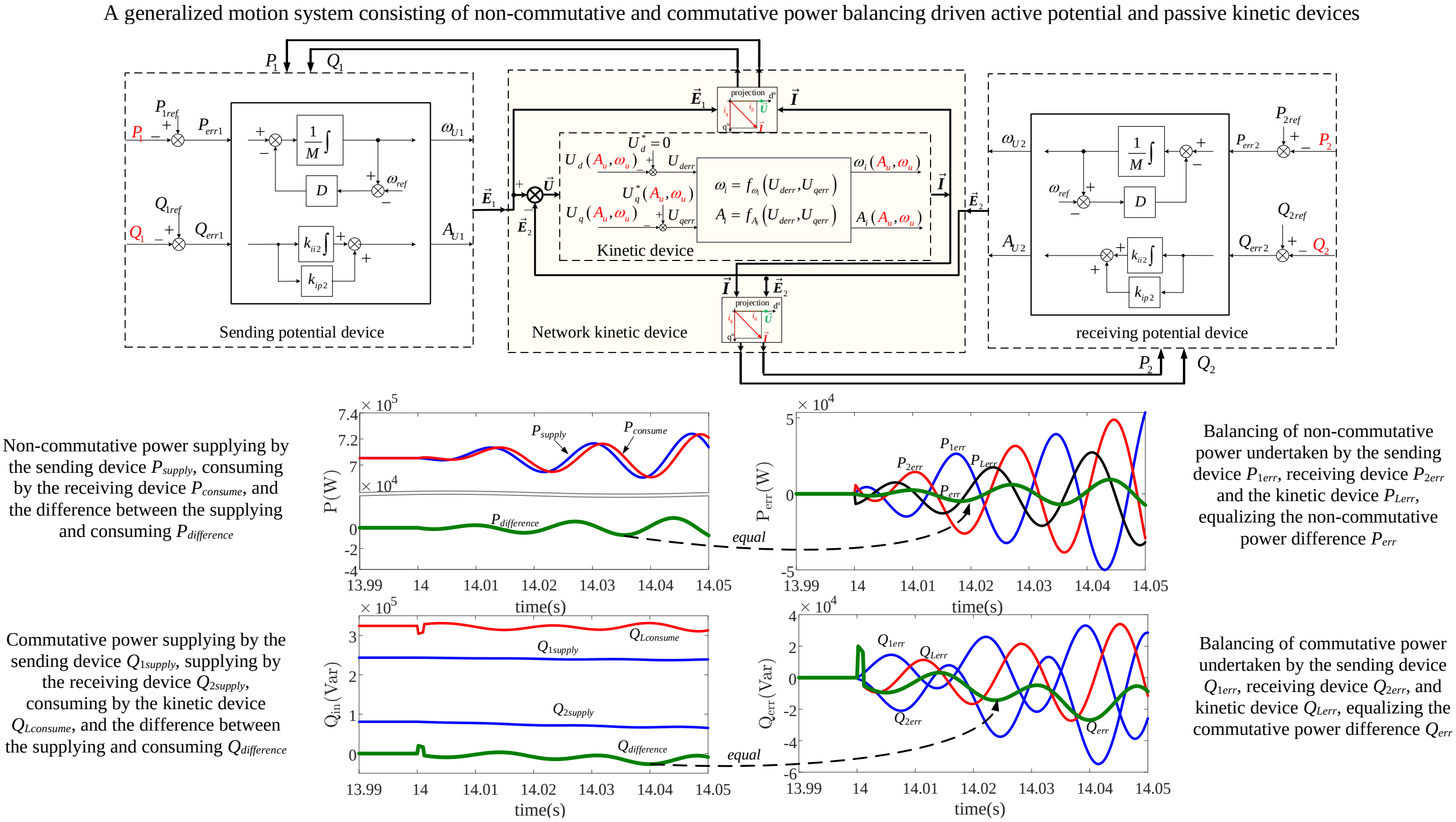

**Fig. 5 Balancing of non-commutative power demonstrated by the difference between the supplying to the source active device and consuming by the load active device undertaken by the unbalancing of the source and load active devices and the network passive device, as well as balancing of commutative power demonstrated by the difference between the supplying to the source and load active devices and consuming by the network passive device undertaken by the unbalancing of the source and load active devices and network passive device, representing an unified methodology of modeling for an active potential device and passive kinetic device composed mechanical system.**

First of all, it will be the non-commutative and commutative power generated from the in-phase and quadrature projection of current over voltage multiplied by amplitude of voltage which represents the power from the passive kinetic device applied to the active potential device, that will be equal to the one generated from the in-phase and quadrature projection of voltage over current multiplied by amplitude of current which represents the power from the active potential device applied to the passive kinetic device, as opposed to the applied force equilibrium governing the action-reaction between potential and kinetic device with the Newton’s law of motion. Instead of the applied force based equilibrium, the power based one with the relation of integration to energy turns out to be a more essential representation of equilibrium for action-reaction, given conservation of energy being the first principle constraint in the inference relation of causation driving the motion.

Then among the energy sending and receiving node potential devices and the kinetic device on the flowing path, the non-commutative power supplied and consumed by the potential devices will be balanced by the non-commutative power accumulation of the potential devices and the kinetic device, while the commutative power supplied by the potential devices and consumed by the kinetic device will be balanced by commutative power accumulation of the potential devices and kinetic device, implying that non-commutative and commutative power conservation is an independent and yet complete set for characterizing the conservation of the observed variable power in a motion system. The power at any time instant and the energy between any time interval with the supplying and the consuming as well as the accumulating will be inherently balanced, and it is therefore the conservation of non-commutative and commutative power and energy that governs the operation of the motion system, instead of the observed variable counterpart by default in physics and mathematics, as shown in Fig.5. Noting that the accumulation of non-commutative or commutative power with either potential or kinetic device shall be consisting of not only storage of power but also loss of commutative and non-commutative power as well, while the stored energy will retain with the devices, the lost energy will vanish upon removal of the applied force.

Hereafter the node potential device with frequency-amplitude of internal voltage as response and driven from non-commutative and commutative power balancing as stimulation, together with the network kinetic device with non-commutative and commutative power at output of the potential device as response and driven from frequency-amplitude of internal voltage of potential device as stimulation will be treated as basic composition of structure for the system. The network kinetic device so named works essentially on the basis of the kinetic device analyzed in the last section with the summing of internal voltages of the potential devices forms the voltage over the kinetic device and driving the current through the kinetic device. Then the evolution of a motion system will be governed by interactions between node potential and network kinetic devices in term of non-commutative and commutative power distributions, which will be further determined by the interactions between non-commutative and commutative power distributions across node potential and network kinetic devices, constrained to non-commutative and commutative power balancing of the system.

In comparison to the node potential devices the center role of the network kinetic devices in the evolution has not been duly recognized and studied in the history. Essentially it is the network kinetic devices that will work as center of a motion system coordinating the spatially distributed active potential devices via the regulation of the commutative power consumption as well as non-commutative and commutative power accumulation inherent with the kinetic devices, for synchronization of not only angular frequency as conventionally recognized but also rate of change of amplitude of the potential devices, the loss of synchronization of the both of which conceptually shall lead to unbalancing regulation of the kinetic devices and therefore force of recovering for the synchronization in the system [4]. Noting that unlike in the non-commutative power conservation scenario, where the supplying and consuming will be unidirectional and non-cyclic, in the commutative power conservation scenario however, the supplying and consuming will be bidirectional and cyclic, and is therefore believed to be the core obstacle in recognizing the inertia nature of the potential and kinetic motion.

## Dual inertial invariance pattern of evolution for potential and kinetic device of matter and motion

Considering yet the potential and kinetic represented coupled system as shown in Fig. 1,with the node potential devices regulating the frequency and amplitude of the internal voltage in response to the balancing of the input and output non-commutative and commutative power, and the network kinetic devices regulating the non-commutative and commutative power at the output of the node potential device in response to the frequency and amplitude of the internal voltage of the node potential devices, the increments of the non-commutative and commutative power together with the frequency and amplitude variables will be dominated by the exchange of non-commutative and commutative power between the node potential and network kinetic devices under the constraints of non-commutative and commutative power balancing of the system. Then depending on the initial operating points of the hidden variables, the increments will necessarily evolve in the form of complex exponential function with time varying real part and imaginary part of the function upon balanced initial operating points, and however will evolve with real exponential function in addition with also time varying real part of the function upon unbalanced initial operating points in relation to boundary conditions of the problems or equations. The balanced initial operating point scenario is discussed as follows, with the regularity of inertial invariance sequence remains applicable also to the unbalanced situation.

Evolution of relationship between state of motion and force of application in self-similar sequence from the present to the succeeding reference frame of inertia – from the n-th to the (n+1)-th form of device

Evolution of state of motion and force of application in self-similar sequence from the present to the succeeding reference frame of inertia – from the n-th to the (n+1)-th form of mode

（only amplitude evolution is shown as example）

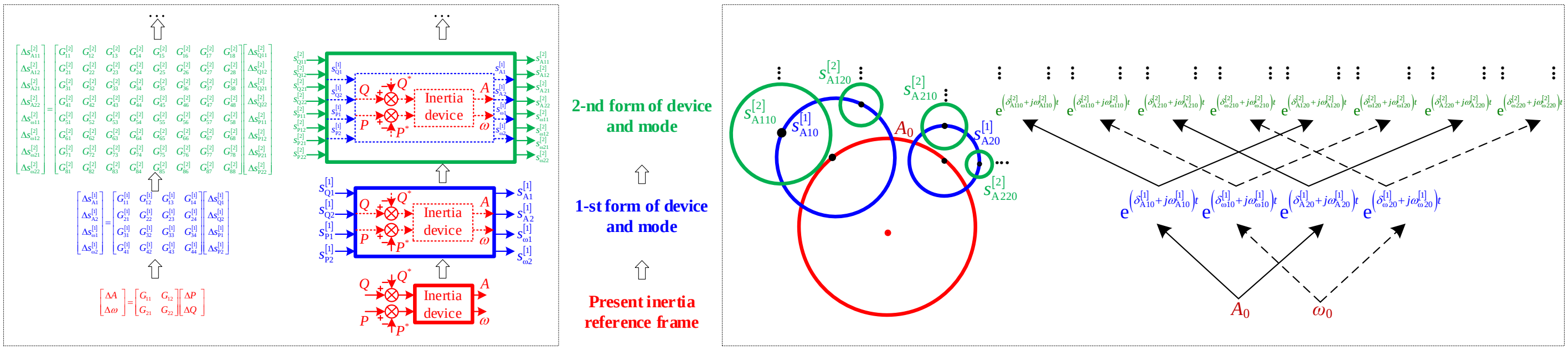

**Fig. 6 Duality between the characteristics of an object in motion and the state of motion of the object due to non-commutative and commutative energy conservation in a mechanical motion system, simulation showing on the basis of the present inertia reference frame of state of motion the derivation of a new state of motion of new inertia reference frame, until stable equilibrium point of operation is reached, demonstrating the causality between non-commutative and commutative energy conservation governing the operation and hidden variable self-similar sequence of evolution in a mechanical motion system.**

Under non-commutative and commutative power balancing constraints, the initial non-commutative and commutative power deviations will drive frequency and amplitude deviations creating first form of node potential devices, and the frequency and amplitude deviations will then drive non-commutative and commutative power deviations creating first form of network kinetic devices, the iterations of deviations with variables of the node potential and network kinetic devices will lead to first form of dominant negative damping modes with first form of complex frequency for each of the first form of modes, emerging with each of the non-commutative and commutative power variables as well as the frequency and amplitude variables generating first form of inertia for the complex exponential motion correspondingly, so long as the characteristics of the node potential and network kinetic devices so created upon the deviations remain linear and the complex frequencies remain constant, during the interactions between the characteristics of devices and the deviations, under the constraint of non-commutative and commutative energy conservation of the motion system, as shown in Fig. 6.

With growth of the modes breaking the linearity boundary, and with still the constraints of non-commutative and commutative power balancing in place, the first form complex frequency deviations with the non-commutative and commutative power variables will drive first form complex frequency deviations with the frequency and amplitude variables creating second form of node active devices, and the first form complex frequency deviations with the frequency and amplitude variables will drive first form complex frequency deviations with the non-commutative and commutative power variables creating second form of network passive devices, the iterations of the deviations with variables of the potential and kinetic devices will lead to second form of dominant negative damping modes with second form of complex frequency for each of the second form of modes, emerging with each of the first form complex frequencies of the non-commutative and commutative power variables as well as the frequency and amplitude variables generating second form of inertia for the complex exponential motion correspondingly, so long as the characteristics of the node potential and network kinetic devices upon the deviations remain linear.

Under the same non-commutative and commutative power balancing constraints, the evolution will be continuing on with the n-th form complex frequency deviations creating (n+1)-th form of node potential and network kinetic devices, and the iterations of the deviations will lead to (n+1)-th form of negative damping modes with (n+1)-th form of complex frequency for each of the (n+1)-th form of modes, emerging with each of the n-th form complex frequencies of the non-commutative and commutative power variables as well as the frequency and amplitude variables generating (n+1)-th form of inertia for the complex exponential motion correspondingly, so long as the characteristics of the node potential and network kinetic devices upon the deviations remain linear and until no further dominant negative damping modes shall occur. Noting that the number of state variables for the motion system will be amplified by the number of dominant modes after each interval of inertial evolution.

As a conclusion, the evolution of the universal mode of complex exponential motion from the n-th form of devices and the dual n-th form of modes to the (n+1)-th form of devices and the dual (n+1)-th form of modes follows an inherent self-similar balancing-and-unchanging and unbalancing-and-changing linear motion sequence, i.e. a generalized dual inertial invariance sequence of pattern for the evolution of matter and motion, essentially reflects the duality between the evolution of the state of the motion with the mode and the evolution of the object in motion with the device, under the constraint of the non-commutative and commutative power balancing of the motion system throughout the evolution.

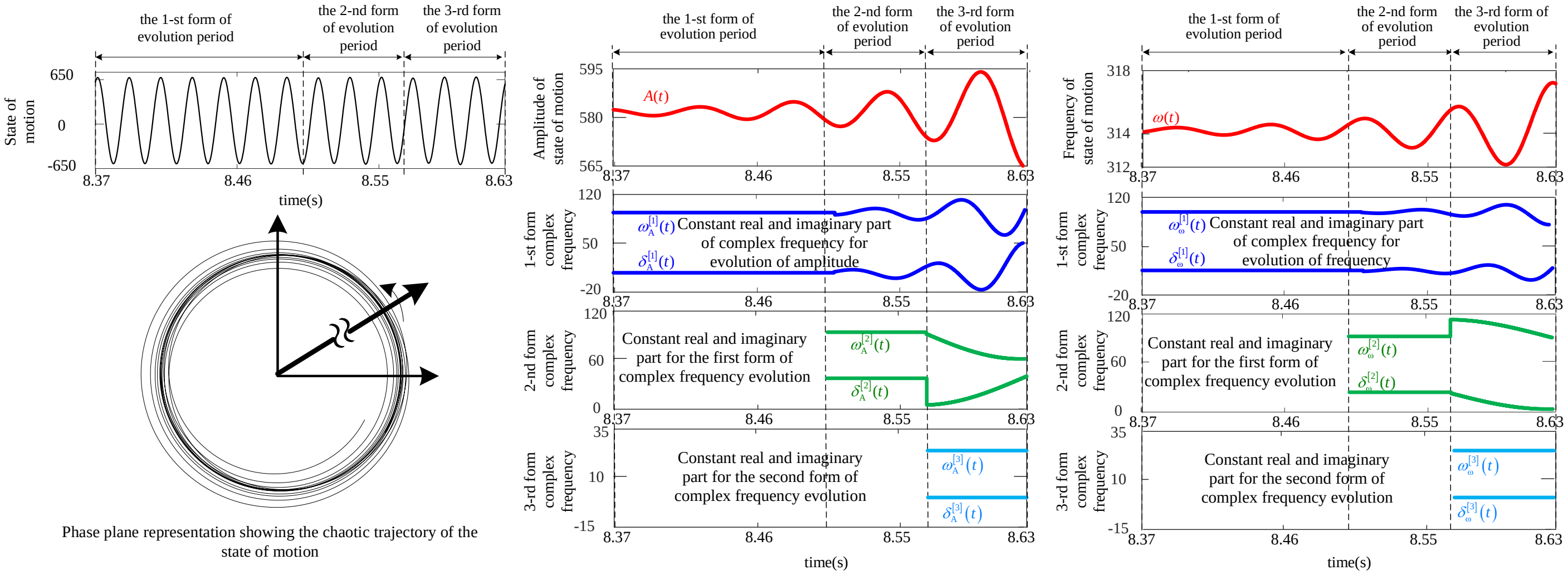

**Fig. 7 Evolution in self-similar sequence for the state of motion in the exemplified mechanical motion system, simulation showing the rotational frequency and translational amplitude of the state of motion, as well as the first form, second form and the third form of complex frequency, demonstrating the inherent mechanism of evolution of the state of motion from the present balancing-and-unchanging frame to a new state of motion of a new balancing-and-unchanging frame due to non-commutative and commutative energy conservation, until an equilibrium point of operation is reached.**

On the other hand, the co-homology sequence which has been found extensively existing in diversified fields of mathematics also follows an self-similar reference frame sequence in term of the common co-residual architecture expressed in the evolution of differential form as that of the n-th form of device and the evolution of manifold as that of the n-th form of mode [22][23], indicating that the physics of the mechanism for the co-homology sequence which remains unknown is expected to be lying right in the hidden variable driven cause and effect sequence of evolution for the complex exponential motion, considering non-commutative and commutative energy conservation being universally the first principle constraint for a generalized motion system. The transformation between observed variable based relationship and hidden variable based relationship as “differential” operator in the self-similar evolution of the object or system, in correspondence to the transformation between observed variable and hidden variable as “boundary” operator in the self-similar evolution of the applied force or state of motion, representing the duality between the object in motion and the applied force or state of motion in a non-commutative and commutative energy conservative system as it evolves. In other words, an observed variable nonlinear system with interactive characteristic of object and state of motion is now de-embedded into a hidden variable sequence of linear system, with the pattern of de-embedding is shown in Fig.7 [24].

## Application prospect of the holistic mechanics and analytics framework to generalized energy conservation system

**Holistic hidden variable based mechanics and analytics framework.** While the application of the reductionistic force-matter-motion-energy hierarchy of concepts based on Newton’s law of motion and calculus is limited only to the linear conservative system scenario providing quantifiable causality, the hidden dimensional hierarchy of concepts establishes a holistic framework of mechanics and analytics with dual physical and mathematical connotations also for the nonlinear non-conservative motion, with the hidden variable based energy conservation as constraint to evolution in the place displacing the observed variable based energy conservation convention, the hidden variable based inertial motion as mechanism for evolution in the place displacing the observed variable based forced motion convention, as well as the hidden variable based inertial invariance sequence as pattern of evolution in the place displacing the observed variable based functional series convention, which have been dominating the development of classic mechanics and analytics [25] even though the reductionistic limitations were widely discussed.

**Minimal physical and mathematical pattern of structure and limitation of observed variable based representation.** A energy conservation system by natural will be a potential and kinetic represented system that shall enable sustainability in the base closed system scenario with only commutative energy exchanging between the potential and kinetic devices, and then in the open system scenario with also non-commutative energy transferring through the potential and kinetic devices, with the balancing and unbalancing of the commutative and non-commutative of power will be driving the unchanging or changing of the translational and rotational state of the potential or the kinetic motion, which will be dominating the evolution of the state under the constraint of commutative and non-commutative conservation of energy in the system.

Then for a system to be studied a holistic partition based on the potential and kinetic function will have to be understood first, especially for actively controllable system involving self-sustainable oscillators typical of nonlinear dynamics, as opposed to the convention of reductionistic partition based on the individual composition of the structure in a system. In other words, instead of in Newtonian mechanics with the exclusive inertia motion cognition of observed variable based uniform linear motion, it is the hidden dimensional unbalancing-and-changing inertial structure that shall be deployed to be the minimal physical pattern of structure for understanding an energy conservative system, as shown in Fig. 3 and Fig. 4 with the hidden variables displacing the observed variables as shown in Fig. 1 [26][27]. Meanwhile, it is the hidden dimensional amplitude/frequency as complex variable state of motion and dual in-phase/quadrature projection as complex variable force of application, that shall be deployed to be the minimal mathematical pattern of structure for developing the analytics for an energy conservative system, as opposed to the real/imaginary part or amplitude/phase structured complex variable as representation for the state of motion or force of application, which will not reflect the balancing-unbalancing and unchanging-changing mechanism of evolution for the state of motion in a potential and kinetic energy represented system.

**Physical mechanism for the least-action principle and hidden dimensional energy conservation constraint.** In fact, the least-action concept including Hamiltonian and Lagrangian from potential and kinetic energy in one way can be regarded as a holistic framework of mechanics related to conformance to conservation of energy governing the evolution. Given however the understanding on the hidden dimensional balancing and unbalancing of force of application driving the hidden dimensional unchanging and changing of state of motion, mechanistically the observed variable based analytical mechanics will not be able to reach universally consistent solutions for nonlinear non-conservative problems. When the potential and kinetic energy are appropriately represented under the hidden variable hierarchy of concepts, the non-commutative composition as difference between the potential and kinetic energy in the Lagrangian setting up the least-action shall disappear while only the commutative composition shall remain, the integration of which will naturally keep itself to a limited magnitude of initial storage of energy along the trajectory. Given however the challenge in representing the nonlinear non-conservative impact on the potential and kinetic energy composition under the observed dimensional hierarchy of concepts, the application of the least-action principle will be necessarily inexplicit as has being witnessed in physics.

Noting meanwhile that for the Hamiltonian again when appropriately represented under the hidden variable hierarchy of concepts, the non-commutative composition will remain while the commutative composition will disappear, suggesting that the physics of the Hamiltonian and Lagrangian shall lie in the non-commutative and commutative energy conservation that governs system operation, which is only mathematically recognized in the observed variable hierarchy of concepts for the linear conservative situation. It turns out that instead of the least-action concept the commutative and non-commutative energy conservation constraint shall have to be deployed as foundation for the potential and kinetic energy represented mechanics [28].

**Inertial invariance sequence as physical mechanism for co-homology and limitation of the Fourier transformation.** The homology and co-homology sequence in topology of mathematics can also be regarded as a holistic angle of analytics related to symmetrical pattern of the evolution, while mechanism for the extensive existence of homology and co-homology structure across physics and mathematics has not been universally understood, including the de Rham and Morse co-homology in relation to Poincare duality and Hodge theory, the concept in general has been regarded to be a dominating way of methodology for understanding the pattern and evolution of a topological or geometrical space, based conceptually on the help of the cycle and boundary chain in the homology algebra. With the universality of the potential and kinetic energy concepts and therefore the hidden dimensional framework of mechanics and analytics as presented, mechanism for homology and co-homology as common pattern of evolution is expected to be lying right in the dual inertial invariance sequence resembling the co-residually structured homology and co-homology chain. Analytics based on the dual inertial invariance sequence shall enable for causal reasoning for the evolution of potentially a generalized topological or geometrical space.

In contrast, while the inertial invariance sequence concept generated spontaneously from the constraint of energy conservation will inherently conform to the conservation, the Fourier transformation generated from division and combination of calculus based from the reductionistic perspective however will inevitably violate the constraint of energy conservation, though mathematically the equivalence between them exists. In this perspective the inertial invariance sequence concept shall be deployed for a broad scope of subjects where the Fourier transformation considered the fit including expectedly for harmonic analysis and differential equations as well as representation of Lie group for examples.

**Inertial invariance sequence as causal interpretative methodology for non-linear differential equations.** Given the holistic mechanics and analytics framework presented, including the hidden rather than observed variables to be deployed, two-dimension rather than one-dimension conservation constraint to conform to, as well as the inertial invariance sequence rather than functional series to follow with, ordinary or partial differential equations in observed variables including the Van der Pol and Stuart-Landau oscillators for examples, will have to be first translated into the ones in hidden variables by referring back to the physics, as demonstrated by Fig. 5 in hidden variables in comparison to Fig. 1 in observed variables, and following then with the self-similar pattern of inertial invariance sequence proceeding from the balanced operating points defined by the equations, as shown in Fig. 6. In contrast even though symmetry and group has been conceived to be potentially the universal methodology, without recognizing the hidden variable based physics as presented behind differential equations however, the application has also been limited for the reason of causal interpretativeness [28].

On the other hand, as the state of motion will necessarily evolve to comply with the inertial invariance sequence, the first principle constraint of hidden variable energy conservation becomes inviolable and the sole criteria for judging the rationality of the solutions [7]. As addition of terms of functional series does not conform to the physics of evolution, conventional cognition on number of terms of functional series does not hold a coherent relation to the degree of approximation as has been conceived to be.

## Conclusion

Unlike the observed variable based reductionistic mechanics and analytics, the presented hidden variable based holistic mechanics and analytics framework applies with quantifiable causality not only to the linear conservative but also the nonlinear non-conservative problems, while demonstrated with a representative potential and kinetic represented system in the paper, the force-matter-motion-energy hierarchy of concepts with dual physical and mathematical connotations are outlined in the following:

**1.** As the first principle constraint for a system has been recognized in mechanics being the one-dimensional conservation of summation of the potential and kinetic energy, it is essentially the conservation of the two-dimensional commutative and non-commutative of the potential and kinetic energy which will govern the evolution of the system, revealing the underlying limitations behind the concepts of Hamiltonian and Lagrangian as well as least-action in analytical mechanics.

**2.** It is also recognized that for either the potential or kinetic device it is the balancing or unbalancing of the commutative and non-commutative power that will drive the unchanging or changing of the translational and rotational state of motion of the device, an observed variable based forced motion is therefore a hidden variable based inertial motion, and the evolution is therefore causal and interpretable just as the uniform linear motion. The hidden variable inertial structure for potential or kinetic device and the associated complex variable and complex function are expected to represent from the holistic perspective a minimal pattern of structure for physics and mathematics in the force-matter-motion-energy problems.

**3.** Then as the present inertial balancing and unchanging state of invariance of the matter system continues to evolve, the observed variable based change from the present state of invariance will be governed by hidden variable based invariance of the observed based change, until no further change to the hidden variable based invariance will be formed, leading spontaneously to a generalized dual inertial invariance sequence of pattern for the evolution of matter and motion, which shall explain the naturalness of the widely found co-homology sequence and further represent a generalized causal approach for differential equations.

While problems and equations will need to be formulated with the observed variable based reductionistic mechanics and calculus of analytics, they will have to be comprehended under the hidden variable based holistic mechanics and analytics framework, moving forward a comprehensive extension of details as well as applications to diversified disciplines will need to be developed on the basis of what is presented, including hidden variable based causal inference for artificial intelligence for example.

It is also expected that the concept of commutative and non-commutative structure of conservation determining translational and rotational state of motion when generalized will be applicable also to subjects beyond mechanics and analytics. Actually, the observed variable challenges and hidden variable methodologies apply also to Algebra problems of matrix eigenvector and polynomial zero, and correspondingly a holistic algebra mechanics and analytics framework with consistent hierarchy of concepts can also be established which will be presented separately [29][30].

## Method

### Simulated System and Measurement

Simulations are implemented in a test system with a sending and a receiving end active potential devices using energy storage driven virtual synchronous generators as well as an inductor of passive kinetic device in MATLAB Simulink, with the block diagram of the virtual synchronous generator as shown in Fig. 2. The system is stable with each of the active or passive device in balanced operation before the occurrence of a disturbance to the amplitude of the state of motion of the second active potential device. The details for the simulated system as well as algorithm for de-embedding the state of motion of an active potential device can be seen in the uploaded simulation files.

The alternative value of the voltage and the current is directly measured from the simulation, while the frequency and amplitude of voltage and current as well as phase difference etc. is measured through phase-locked-loop.

### Inertia motion of inductor as passive kinetic device in active motion system

Motion of a passive kinetic device of inductor in an active motion system will be a two-dimension inertia motion due to independent and complete non-commutative and commutative energy conservation governing the operation. With an alternative voltage of time varying frequency and amplitude applied, the current produced through the inductor based on integration by parts will be as follows:

$$
\begin{aligned}
&I(t) = A_i(t)\sin\left(\int \omega_i(t)dt\right) = \frac{1}{L}\int A_u(t)\cos\left(\int \omega_u(t)dt\right)dt \\
&= \frac{1}{L}\left(\begin{aligned}
&\frac{A_u(t)}{\omega_u(t)}\sin\left(\int \omega_u(t)dt\right) \\
&+\left(\frac{A_u(t)}{\omega_u(t)}\right)'\frac{1}{\omega_u(t)}\cos\left(\int \omega_u(t)dt\right) - \left(\left(\frac{A_u(t)}{\omega_u(t)}\right)'\frac{1}{\omega_u(t)}\right)'\frac{1}{\omega_u(t)}\sin\left(\int \omega_u(t)dt\right) + \ldots
\end{aligned}\right) \\
&= \frac{1}{L}\frac{A_u(t)}{\omega_u(t)}\sin\left(\int \omega_u(t)dt\right) \\
&+ \frac{1}{L}\left(\sum_{b=1}^{\infty}(-1)^{b+1}A_{i(2b)}(t)\right)\cos\left(\int \omega_u(t)dt\right) + \frac{1}{L}\left(\sum_{b=1}^{\infty}(-1)^{b}A_{i(2b+1)}(t)\right)\sin\left(\int \omega_u(t)dt\right)
\end{aligned}
\tag{A1}
$$

where

$$
A_{i1}(t) = \frac{A_u(t)}{\omega_u(t)},\ A_{i2}(t) = \frac{1}{\omega_u(t)}A'_{i1}(t),\cdots,\ A_{ib}(t) = \frac{1}{\omega_u(t)}A'_{i(b-1)}(t),\cdots
$$

then we have:

$$
\begin{aligned}
&A_i(t) = \frac{1}{L}\sqrt{\left(\frac{A_u(t)}{\omega_u(t)} + \sum_{b=1}^{\infty}(-1)^{b}A_{i(2b+1)}(t)\right)^2 + \left(\sum_{b=1}^{\infty}(-1)^{b+1}A_{i(2b)}(t)\right)^2} \\
&\omega_i(t) = \omega_u(t) + \left(\arctan\frac{\left(\sum_{b=1}^{\infty}(-1)^{b+1}A_{i(2b)}(t)\right)}{\left(\frac{A_u(t)}{\omega_u(t)} + \sum_{b=1}^{\infty}(-1)^{b}A_{i(2b+1)}(t)\right)}\right)'
\end{aligned}
\tag{A2}
$$

where $A_i$ and $A_u$ are the amplitude of the current and voltage respectively, $\omega_i$ and $\omega_u$ are the frequency of the current and voltage respectively. $L$ is value of the inductor.

As is shown by (A2), the frequency and amplitude of the current is both a function of not only the zero-order primitive but also the high-order derivatives of the frequency and amplitude of the voltage. As a result, the in-phase and quadrature projection of the voltage over the current and therefore the non-commutative and commutative power is also both a function of not only the zero-order primitive but also the high-order derivatives of the frequency and amplitude of the voltage. While the non-commutative power component related to the in-phase projection which is solely primitive dependent is zero, the commutative power component related to the quadrature projection which is solely primitive dependent can be deducted by the first term in (A1). With the projection related power represents the supplying to the passive kinetic device, and the normally present primitive dependent component represents the consuming by the passive kinetic device, then the balancing will be normally absent derivative dependent representing the accumulation of non-commutative and commutative power over the passive kinetic device.

Therefore, as long as the frequency and amplitude of the voltage remain constant, the supplying and consuming will be balanced and the frequency and amplitude of the current will remain constant. On the other hand, when the frequency and amplitude of the voltage becomes time varying, the supplying and consuming of non-commutative and commutative power will be unbalanced driving the changing of the frequency and amplitude of the current. Therefore, the motion of an inductor in active motion system is essentially a two-dimension inertia motion, as illustrated below in Fig. A1.

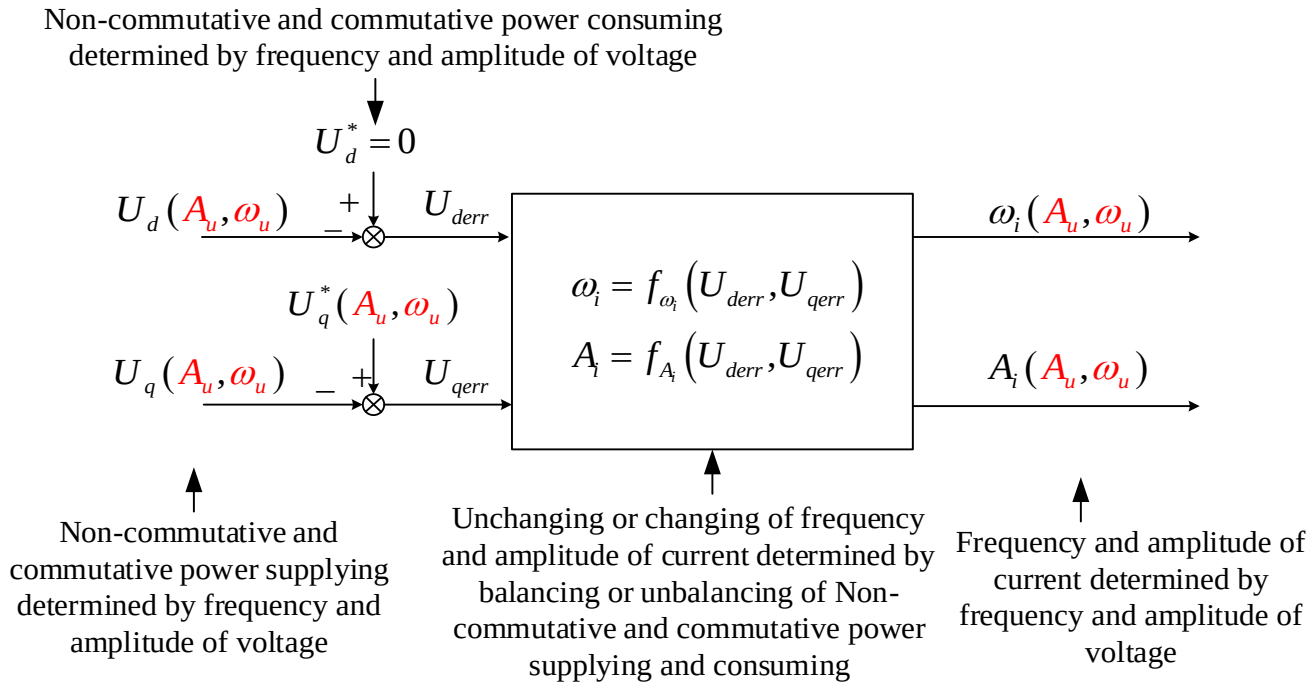

**Fig. A1 Motion of an inductor in active motion system is essentially a two-dimension inertia motion. (The non-commutative and commutative power is illustrated by the in-phase and quadrature projection of voltage over current for simplicity.)**

## Inertia motion of inductor as passive kinetic device in passive motion system

Motion of a passive kinetic device of inductor in a passive motion system will be a one-dimension inertia motion due to the one-dimension energy conservation governing the operation. With an alternative voltage of time varying real and imaginary part of the complex frequency, the current produced through the inductor based on integration by parts will be as follows:

$$
\begin{aligned}
I(t) &= A_{i0} e^{\int \delta_i(t)dt} \sin\left(\int \omega_i(t)dt\right) = \frac{1}{L}\int A_{u0} e^{\int \delta_u(t)dt} \cos\left(\int \omega_u(t)dt\right)dt \\
&= \frac{A_{u0}}{L}\left(\begin{array}{l}
\dfrac{1}{\omega_u(t)} e^{\int \delta_u(t)dt} \sin\left(\int \omega_u(t)dt\right) \\
+\left(\dfrac{e^{\int \delta_u(t)dt}}{\omega_u(t)}\right)' \dfrac{1}{\omega_u(t)} \cos\left(\int \omega_u(t)dt\right) \\
-\left(\left(\dfrac{e^{\int \delta_u(t)dt}}{\omega_u(t)}\right)' \dfrac{1}{\omega_u(t)}\right)' \dfrac{1}{\omega_u(t)} \sin\left(\int \omega_u(t)dt\right) + \cdots
\end{array}\right) \\
&= \frac{A_{u0}}{L} e^{\int \delta_u(t)dt}\left(f_c\left(\delta_u(t),\omega_u(t)\right)\cos\left(\int \omega_u(t)dt\right) + f_s\left(\delta_u(t),\omega_u(t)\right)\sin\left(\int \omega_u(t)dt\right)\right) \\
&+ \frac{A_{u0}}{L} e^{\int \delta_u(t)dt}\left(\begin{array}{l}
f_{dc}\left(\delta_u'(t),\omega_u'(t),\delta_u''(t),\omega_u''(t),\cdots\right)\cos\left(\int \omega_u(t)dt\right) \\
+ f_{ds}\left(\delta_u'(t),\omega_u'(t),\delta_u''(t),\omega_u''(t),\cdots\right)\sin\left(\int \omega_u(t)dt\right)
\end{array}\right)
\end{aligned}
\tag{A3}
$$

where $f_c\left(\delta_u(t),\omega_u(t)\right) = \dfrac{\delta_u(t)}{\omega_u^2(t)} - \dfrac{\delta_u^3(t)}{\omega_u^4(t)} + \dfrac{\delta_u^5(t)}{\omega_u^6(t)} - \cdots$;

$f_s\left(\delta_u(t),\omega_u(t)\right) = \dfrac{1}{\omega_u(t)} - \dfrac{\delta_u^2(t)}{\omega_u^3(t)} + \dfrac{\delta_u^4(t)}{\omega_u^5(t)} - \cdots$;

$f_{dc}\left(\delta_u'(t),\omega_u'(t),\delta_u''(t),\omega_u''(t),\cdots\right) = \left(\sum\limits_{b=1}^{\infty}(-1)^{b+1} B_{i(2b)}(t)\right) - f_c\left(\delta_u(t),\omega_u(t)\right)$;

$f_{ds}\left(\delta_u'(t),\omega_u'(t),\delta_u''(t),\omega_u''(t),\cdots\right) = \left(\sum\limits_{b=1}^{\infty}(-1)^{b} B_{i(2b+1)}(t)\right) - f_s\left(\delta_u(t),\omega_u(t)\right)$;

$B_{i1}(t) = \dfrac{1}{\omega_u(t)} e^{\int \delta_u(t)dt}, B_{i2}(t) = \dfrac{1}{\omega_u(t)} B_{i1}'(t), \cdots, B_{ib}(t) = \dfrac{1}{\omega_u(t)} B_{i(b-1)}'(t), \cdots$;

then by using the simplified form of the above expression we have:

$$
\begin{aligned}
\delta_i(t) &= \delta_u(t) + \left(\ln\sqrt{\left(f_c + f_{dc}\right)^2 + \left(f_s + f_{ds}\right)^2}\right)' \\
\omega_i(t) &= \omega_u(t) + \left(\arctan\frac{\left(f_c + f_{dc}\right)}{\left(f_s + f_{ds}\right)}\right)'
\end{aligned}
\tag{A4}
$$

As is shown by (A4), the real and imaginary part of complex frequency of the current is both a function of not only the zero-order primitive but also the high-order derivatives of the real and imaginary part of complex frequency of the voltage. As a result, the in-phase and quadrature projection of the voltage over the current and therefore the damping and oscillating power is also both a function of not only the zero-order primitive but also the high-order derivatives of the real and imaginary part of complex frequency of the voltage. The damping power component related to the in-phase projection which is solely primitive dependent, as well as the oscillating power component related to the quadrature projection which is solely primitive dependent can both be deducted by the first term in (A3). With the projection related power represents the supplying to the passive kinetic device, and the normally present primitive dependent component represents the consuming by the passive kinetic device, then the balancing will be normally absent derivative dependent representing the accumulation of damping and oscillating power over the passive kinetic device.

Therefore, as long as the real and imaginary part of complex frequency of the voltage remain constant, the supplying and consuming will be balanced and the real and imaginary part of complex frequency of the current will remain constant, on the other hand when the real and imaginary part of complex frequency of the voltage becomes time varying, the supplying and consuming of damping and oscillating power will be unbalanced driving the changing of the real and imaginary part of complex frequency of the current. Therefore, the motion of an inductor in passive motion system is essentially a one-dimension inertia motion, as illustrated below in Fig. A2.

Different from the two-dimension scenario, in the one-dimension scenario not only the derivative dependent balancing power of both in-phase and quadrature decomposition is a series of high-order derivative of the complex frequency, the primitive dependent consuming power of both in-phase and quadrature decomposition is now also a series of however high-order power of the complex frequency.

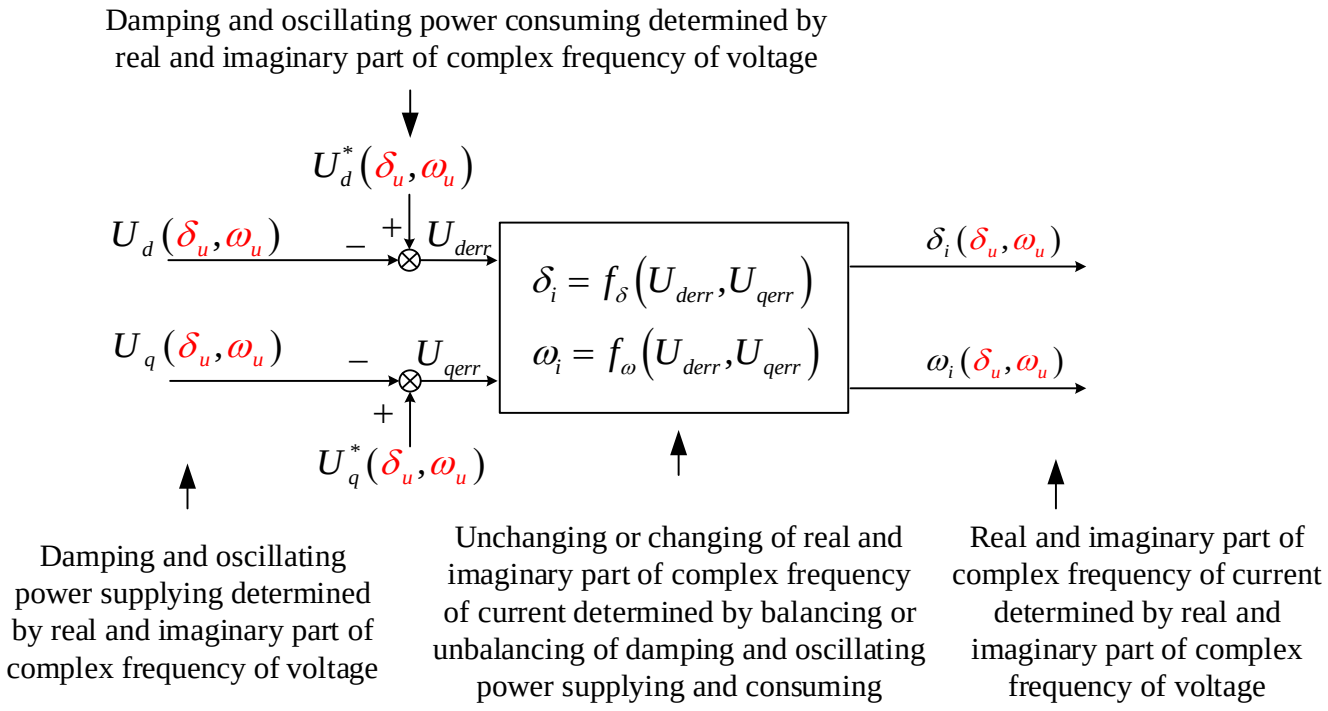

**Fig. A2 Motion of an inductor in passive motion system is essentially a one-dimension inertia motion. (The damping and oscillating power is illustrated by the in-phase and quadrature projection of voltage over current for simplicity.)**

## Reference

1. Newton, I. Mathematical Principles of Natural Philosophy (Cambridge Univ. Press, 2021).
2. Cohen, I. B. The Birth of A New Physics (W. W. Norton & Company, 1960).
3. Guckenheimer, J. & Holmes, P. Nonlinear Oscillations, Dynamical Systems, and Bifurcations of Vector Fields (Springer, 1983).
4. Mainzer, K. Symmetry and Complexity: The Spirit and Beauty of Nonlinear Science (World Scientific Publishing Company, 2005).
5. Stein, E. M. &Shakarchi, R. Fourier Analysis: An Introduction (Princeton Univ. Press, 1961).

6. Knapp, A. W. Group representation and harmonic analysis from Euler to Langlands. AMS. 43, 410-415 (1996).
7. Hesthaven, J. S. Numerical Methods for Conservation Laws: From Analysis to Algorithms (SIAM Publishing, 2018).
8. Savage, N. Why artificial intelligence needs to understand consequences. Nature. https://doi.org/10.1038/d41586-023-00577-1 (2023).
9. Stein, E. The History of Theoretical, Material and Computational Mechanics - Mathematics Meets Mechanics and Engineering (Springer, 2014).
10. Pontryagin, L. S. Ordinary Differential Equations (Elsevier, 1962).
11. Heltberg, M. S., Jiang, Y. & Fan, Y., et al. Coupled oscillator cooperativity as a control mechanism in chronobiology. Cell Syst. 14, 382–391 (2023).
12. Mondragón-Palomino, O., Danino, T. &Selitnkhanov, J., et al. Entrainment of a population of synthetic genetic oscillators. Sci. 333, 1315–1319 (2011). 79
13. Stuart, J. T. On the non-linear mechanics of wave disturbances in stable and unstable parallel flows. J. Fluid Mech. 9, 353–370 (1960).
14. Arenas, A., Díaz-Guilera, A. &Kurths, J., et al. Synchronization in complex networks. Phys. Rep. 469, 93–153 (2008).
15. Schantz, H. G. The Art and Science of Ultra-Wideband Antennas (Artech House, 2005).
16. Stein, E. M. & Murphy, T. S. Harmonic Analysis: Real-Variable Methods, Orthogonality, and Oscillatory Integrals (Princeton Univ. Press, 1993).
17. Zhong, Z. Y., Lin, W. & Qin, B. Modulating biological rhythms: a non-computational strategy harnessing nonlinearity and decoupling frequency and amplitude. Phys. Rev. Lett. 131, 138401 (2023).
18. Huygens, C. Horologium Oscillatorium (Muguet, 1673).
19. Tesla, N. Alternating electric current generator. US Patent, 447921 (1891).
20. Larsen, E. V. &Delmerico, R. W. Battery energy storage power conditioning system, US Patent, 19960690293 (1998).
21. Kuramoto, Y. Self-entrainment of a population of coupled non-linear oscillators. Lect. Notes Phys. 39,420–422 (1975).
22. Bott, R. & Tu, L. W. Differential Forms in Algebraic Topology (Springer, 1982).
23. Battiston, F., Amico, E. &Barrat A., et al. The physics of higher-order interactions in complex systems. Nat. Phys. 17, 1093–1098 (2021).
24. Vicsek, T., Shlesinger, M. & Matsushita, M. Fractals in Natural Sciences (World Scientific, 1994).
25. Wegsman, S. How Nother’s theorem revolutionized physics. Quanta Magazine.
26. Ibragimov, R. Lie Group Analysis of Differential Equations: Invariant Solutions of Nonlinear Physical Phenomena (De Gruyter, 2024).
27. Chen, B., Huang, K. &Raghupathi, S., et al. Automated discovery of fundamental variables hidden in experimental data. Nat. Comput. Sci. 2, 433–442 (2022).
28. Bluman, G. W. &Anco, S. C. Symmetry and Integration Methods for Differential Equations (Springer, 2002).
29. Hartnett, K. Echoes of electromagnetism found in number theory. Quanta Magazine. 63 https://www.quantamagazine.org/echoes-of-electromagnetism-found-in-number-theory64 20231012/ (2023).
30. Atiyah, M. Mathematics in the 20th Century. The American Mathematical Monthly 108, 125 654–666 (2001).